\documentclass[10pt,journal,compsoc]{IEEEtran}
\usepackage{amsmath,amsfonts,amssymb}
\usepackage{algorithmic}
\usepackage{algorithm}
\usepackage{array}
\usepackage[caption=false,font=normalsize,labelfont=sf,textfont=sf]{subfig}
\usepackage{textcomp}
\usepackage{stfloats}
\usepackage{url}
\usepackage{verbatim}
\usepackage{graphicx}
\usepackage{cite}

\usepackage{cleveref}

\begin{document}

\title{Performance- and Memory-Aware GPU Acceleration of HEALPix Spherical Convolution}

\author{Dimitrios Aletras and Anastasios Delopoulos,~\IEEEmembership{Member,~IEEE} 
}


\maketitle

\begin{abstract}
Omnidirectional signals appear in a variety of applications, including immersive imaging, robotics and cosmological data processing, and are costly when processed in high resolution in memory limited GPUs. We study the acceleration of GPU spherical convolution on HEALPix graphs. We derive an analytical arithmetic intensity model, and use it to identify three different computational regimes. We propose two fused backends and evaluate them along a third dense matrix implementation. The fused kernels achieve up to $14.4\times$ and $14.7\times$ speedup over the dense backend respectively, each in its own target regime. We propose a closed form backend selection logic to estimate the optimal implementation under a given input configuration, and calibrate a dynamic dispatcher which stays within $10 \%$ of the fastest backend in $97.42\%$ of the cases. We equip the dispatcher with a memory-aware selection rule, that rejects the selected backend if its estimated temporary memory allocation exceeds a ceiling. We demonstrate the memory-aware selector in an end-to-end omnidirectional image denoising scenario, as a means of controlling the speed-to-memory tradeoff: under a ceiling of $1152$~MiB we obtain $1.95\times$ speedup at no extra peak memory, whereas under a cap of $1536$~MiB we achieve $2.5\times$ for about $1.5$~GiB higher peak.
\end{abstract}


\section{Introduction}

\IEEEPARstart{I}{n} recent years, multimedia technology advancements and the focus on providing immersive visual experience have lead to increasing development of Virtual Reality (VR)/Augmented Reality (AR) applications. Specifically, $360^\circ$ images and videos, also characterized as \emph{panoramic, spherical} or \emph{omnidirectional} multimedia, have been prominent due to their gradual adoption by major content platforms such as YouTube or Meta. Besides, spherical signals arise in environment maps, cosmology, geophysical data, and other applications where the signal is naturally defined on the sphere rather than on a planar image grid, shifting the research directions towards omnidirectional vision. So, the need for effective and efficient processing tools naturally becomes crucial and relevant.

\typeout{PW=\the\paperwidth, PH=\the\paperheight}
\typeout{TOP=\the\topmargin, VOFF=\the\voffset, HH=\the\headheight, HS=\the\headsep}
\typeout{TH=\the\textheight, FS=\the\footskip, ODD=\the\oddsidemargin}
\typeout{COLWIDTH=\the\columnwidth}
\typeout{TEXTWIDTH=\the\textwidth}
\typeout{COLSEP=\the\columnsep}

In particular, numerous works have focused on proposing definitions of the convolution operation for spherical signals \cite{refs:bib:spectral:cohen, refs:bib:2d:spherenet, refs:bib:spectral:esteves}, motivated by its ubiquitus role as a basic image processing primitive, realizing smoothing,
denoising, sharpening, Laplacian and gradient signal filtering, as well as serving as a fundamental block of Deep Learning (DL) Convolutional Neural Networks (CNNs) \cite{refs:intro:foundationsCVbook}. Indeed, spherical extensions of the aforementioned concepts can be seen in \cite{refs:intro:sphere_denoising, refs:intro:sphere_denoise_grid, refs:intro:spherepix, refs:bib:sota_vision}. While many methods have operated on 2D projections of panoramic content, in order to leverage mature implementations \cite{refs:bib:2d:spherenet}, others proposed operating directly on the spherical manifold \cite{refs:deepsphere, refs:oslo_conv_paper} to rid the representation from distortion artifacts.

The \emph{On-the-Sphere-Learning-for-Omnidirectional} images (OSLO) operator presented in \cite{refs:oslo_conv_paper} implements spherical convolution for omnidirectional images based on the \emph{Hierarchical Equal Area isoLatitude Pixelization} (HEALPix) sampling scheme.. OSLO uses a fixed ordered neighborhood around each pixel and learned input-output channel weights. This makes OSLO expressive enough to serve as a neural feature update, while still reducing to a local spherical filtering operator in low-channel settings. OSLO therefore provides a concrete operator through which to study the implementation of ordered-neighborhood spherical convolution.

Evaluating this operator efficiently is especially relevant in settings where the available computational resources are limited. For example, XR applications involving 360-degree streaming are bandwidth- and latency-sensitive, and edge-side processing has been proposed to address these requirements \cite{mangiante2017vr_edge,ietf_xr_edge_rfc}. Such infrastructure may serve multiple users or workloads, meaning that the memory available to a particular computation can also be limited. In these cases, evaluating an implementation only in terms of execution time does not account for its memory requirements.

Existing OSLO formulations focus primarily on the operator definition and applications rather than assessing its execution under performance and memory constraints. Straightforward implementations based on dense matrix routines will be shown to exhibit large memory allocation sizes (\cref{sec:results_mem_footprint}), which poses infeasibility concerns under executions on memory-constrained environments.  Consequently, the need for optimization of the operator both in terms of runtime as well as memory consumption is relevant.

This motivates studying OSLO evaluation as a performance- and memory-aware backend selection problem. We derive an analytical model that characterizes the computational cost of the OSLO operator and we use it to identify distinct execution regimes. We implement GPU backends specialized for each separate regime, and introduce a calibrated dispatcher that selects the fastest implementation under the given input configuration. In addition to this speed-oriented mode, we introduce a memory-oriented mode that selects the fastest backend whose estimated temporary allocation fits a user-specified scratch-memory budget.

This work makes the following contributions:

\begin{itemize}
    \item We formulate OSLO as a fixed-degree, ordered-neighborhood graph filtering operator and derive a performance model that exposes how its cost changes with spherical resolution, input and output channel dimensions

    \item We use this model along with an analysis of the operator's computational structure to identify meaningful execution regimes and design three corresponding backend implementations, each targeting a specific regime

    \item We introduce an adaptive OSLO dispatcher which combines the analytical characterization with empirical calibration to select a suitable backend under the given input configuration.

    \item We derive an implementation-specific estimate of temporary memory allocation and extend the selection method to consider memory-constrained execution.

    \item We evaluate the implementations at operator level, considering execution time, memory allocation, and memory traffic. We also study the runtime-memory trade-off in an end-to-end spherical processing network, showing how backend selection affects both execution time and the measured peak memory allocation.
\end{itemize}


\section{Background and Related Work}

\subsection{Spherical Convolution}

Numerous methods have been proposed for the definition of a convolution operator on spherical data. \emph{Planar projection-based convolution} approaches project the omnidirectional content to planar grids, commonly using Equirectangular Projection (ERP) \cite{refs:bib:2d:spherefastfeatures, refs:bib:2d:spherenet}, Cube-Map Projection (CMP) \cite{refs:bib:2d:cmpsalnet,refs:bib:2d:cmpsalgan} or other polyhedral projections \cite{refs:bib:2d:sphereicosahedral}. This enables the use of standard 2D convolution tools, but with the additional concern of accounting for uneven sampling density, discontinuities, and distortion artifacts as a result of the projection. In analogy with the Fourier Transform-based definition of convolution, \emph{Spectral operators} have been proposed for implementing convolution on the sphere. Specifically,
\cite{refs:bib:spectral:esteves} operate in the spherical harmonics domain, however they produce low-expressivity, isotropic convolution filters. The associated computational cost is
\(\mathcal{O}(N \log^2 N)\), where $N$ represents the number of pixels of the input signal. On the other hand,
\cite{refs:bib:spectral:cohen} introduce spherical correlation in
\(\mathrm{SO(3)}\), which supports directional filters, but with a computational
cost of \(\mathcal{O}(N^2)\). Finally, a number of \emph{graph-based definitions} model the pixelization of the spherical as a graph, typically assigning pixels to nodes, connecting with edges adjacent pixels and adopting edge-weighting schemes, and expressing the spherical convolution operator through graph convolution or filtering variants \cite{refs:bib:graph_learning_book}. The OSLO framework, presented in the following section, addresses these exact issues.

\subsection{HEALPix Sampling and OSLO Convolution}
\label{sec:oslo_basics}

Under the HEALPix scheme \cite{resfs:healpix_paper}, the spherical surface is partitioned into equal-area pixels. The base HEALPix resolution comprises 12 base pixels, and each successive resolution results from iteratively splitting each pixel into $2 \times 2$ subpixels of equal-area. According to the NESTED pixel numbering scheme, the parent pixel whose index in binary representation is $\left[ \boldsymbol{P} \right]_2$, produces the 4 child pixels $\left[ \boldsymbol{P}\;| \; b_1b_0\right]_2$, for the binary digits $b_0,b_1 \in \left\{ 0, 1\right\}$. The HEALPix  $r$-th resolution is defined by the parameter $N_{\mathrm{side}} = 2^r$ and results in $N_{\mathrm{pix}} = 12 N_{\mathrm{side}}^2=12 \cdot 2 ^ {2r}$ pixels. It is known that each pixel has exactly $K=8$ neighboring pixels, with the exception of the 24 pixels at the intersection between the equatorial and polar tiles, which have 7 neighbors (and their percentage can be considered negligible for high resolution HEALPix grids). 

Moving forward, \cite{refs:oslo_conv_paper} proposes the use of HEALPix as the underlying sampling scheme, proving that it possesses two desired properties. 1) \emph{Regularity}, meaning that each pixel has the same number of neighbors $K=8$, (with the exception mentioned in the previous paragraph) and the orientation of the neighboring pixels with the center pixel as reference is almost fixed for all hop-1 neighborhoods. In other words, the \textit{neighbors} set of pixel $i$, can be ordered according to the direction of each neighbor relative to the central pixel, by convention: $\mathrm{SW, W, NW, N, NE, E, SE, S}$. This will be referred to as the \emph{standard HEALPix neighbor ordering}. The regularity property allows introducing the notation $\mathcal{N}_i(k)$, with $0 \leq i \leq N_{\mathrm{pix}} -1,  0 \leq k  \leq K - 1$ to denote the index of the $k-$th ordered neighboring pixel of pixel $i$. 2) \emph{Rigidity}, as the relative distance and orientation between neighboring pixels remains consistent on the sphere.

Now let $F_{\mathrm{in}}, F_{\mathrm{out}}$ the dimensions of the input and output multi-channel signals of the convolution operation, respectively.
If $\mathbf{x}_i \in \mathbb{R}^{F_{\mathrm{in}}}$ represents the input features at pixel $i$, and $\mathbf{\Theta}_k^{o} \in \mathbb{R}^{F_{\mathrm{in}}}$ (where $ 0\leq o \leq F_{\mathrm{out}}-1$) is the kernel coefficient of the $o$-output filter for the $k-$th neighbor, then the OSLO convolution is defined in the pixel domain as:
\begin{equation}
\label{eqn:oslo_bib_def}
    \mathbf{y}_i^{o} = \langle \mathbf{\Theta}_0^{o} ,\mathbf{x}_i \rangle + \sum_{k=0}^7 \langle \mathbf{\Theta}_{k+1}^{o}, \mathbf{x}_{\mathcal{N}_i(k)} \rangle \cdot w_{\mathcal{N}_i(k),i}
\end{equation}

where $w_{\mathcal{N}_i(k),i}$ is 0 if the neighbor $\mathcal{N}_i(k)$ of pixel $i$ is missing (to account for the 24 pixels having only 7 neighbors), 1 otherwise. Note that \cref{eqn:oslo_bib_def} can be interpreted as a generalized Message-Passing paradigm \cite{refs:oslo_conv_paper}, a concept tightly coupled with \emph{Graph Neural Networks} (GNN) as well \cite{refs:bib:graph_learning_book}.

Note that \cref{eqn:oslo_bib_def} takes into account only the nearest neighbors (1-hop neighborhood) of each pixel. Although it is possible to modify the definition to extend the convolution support to $n$-hop neighborhood, \cite{refs:oslo_conv_paper} instead proposes to aggregate  $n$ successive $1-$hop convolution operations, to reduce complex neighbor enumeration and increased storage requirements. 

Finally, using the definition as a starting point, it is possible to define strided convolution computation, un-pooling \cite{refs:oslo_conv_paper} as well as an attention variant \cite{refs:oslo_ic}. The OSLO framework has been successfully applied to compression \cite{refs:oslo_conv_paper, refs:oslo_ic} and omnidirectional image denoising \cite{refs:oslo_spheredrunet}.

\subsection{Sparse and Semi-Regular GPU Operators}
\label{sec:rw_sparse_semiregular}

Graph neural network frameworks such as
PyTorch Geometric~\cite{refs:pyg, refs:pyg2} and Deep Graph Library~\cite{refs:dgl} are designed exactly for computations on irregularly structured data, and express many graph layers through message passing, gather-scatter primitives, or sparse matrix operations \cite{refs:dgl}. The \emph{sparse-dense matrix multiplication} (SpMM) and \emph{sampled dense-dense
matrix multiplication} (SDDMM) are predominantly used to implement message-passing schemes and neighborhood aggregation \cite{refs:dgl}, making wide use of COO, CSR, CSC storage formats \cite{refs:pyg2}.  Although these formats support arbitrary sparsity patterns, they introduce indexing overhead and irregular memory access bottlenecks \cite{refs:gnn_advisor}. In contrast, the HEALPix grid used by the OSLO operator is regular, so each node accesses a fixed number of neighbors. The topology is static for a given resolution level, so neighbor indices can be precomputed and reused across computations. Moreover, OSLO uses a slot-specific coefficient matrix, so the neighborhood contribution is not a mere SpMM, rather a sequence of neighbor-specific gather, matrix multiplication and aggregation operations. This makes OSLO less general than arbitrary sparse convolution, but also provides additional implementation opportunities that can be exploited.

\subsection{Performance Characteristics}

GPU kernels (or applications, in general) can be assessed in terms of their \emph{Arithmetic Intensity} ($I$), which is defined as the number of floating-point operations (\emph{total work}, $W$, measured in FLOPs) per byte of memory accessed (\emph{memory traffic}, $Q$) \cite{refs:roofline, refs:roofline_apply}:

\begin{equation}
\label{eqn:ai_def}
    I = \frac{W}{Q}
\end{equation}

Now let $\pi$ denote the peak performance (in $\text{FLOPs/sec}$) and $\beta$ denote the peak memory bandwidth (in $\text{bytes/sec}$) of a specific device. The \emph{roofline model} \cite{refs:roofline} bounds the application performance $P$ by these two hardware ceilings, $P \leq \min\left( \pi, \beta \times I\right)$.
If, for a particular application on a specific hardware accelerator $ I \leq \frac{\pi}{\beta}$, then the application is said to be \emph{memory-bound}, otherwise it is characterized as \emph{compute-bound}. The ratio $\frac{\pi}{\beta}$ is called \emph{Machine Balance} \cite{refs:machinebalance} and defines the \emph{ridge-point} where the two hardware roofs meet (\cref{fig:ai_regimes}).

\subsection{Algorithm co-design and Adaptive Dispatching}
\label{sec:rw_dense_fusion_dispatch}

Modern GPU systems commonly expose multiple algorithmic variants for the same operation and develop mechanisms to select the most performant implementation(s) among them, depending on the input data or underlying device properties.

\paragraph*{2D Convolution} The NVIDIA cuDNN library \cite{ref:impl:cudnn} provides separate implementations for the standard convolution operation, including Winograd and the established FFT-based computation \cite{refs:nvidia_conv_guide}. Notably, \cite{refs:cudnn} also describes the \emph{dense lowering} approach, that is, lowering the convolution computation to an equivalent matrix multiplication so that efficient \emph{General Matrix Multiplication} (GEMM) routines can be leveraged , albeit with significant increase in memory consumption \cite{refs:nvidia_conv_bench}. The cuDNN backend is equipped with a set of predefined \emph{heuristics}, that predict the relative performance of the different implementations for a specific convolution operation, while also providing a time-intensive suite of functions that explicitly benchmarks all algorithms to ensure optimal variant selection \cite{refs:nvidia_conv_guide}.

\paragraph*{BLAS-type computations} Towards optimizing SpMMul, \cite{@refs:dispatch:sparsematmul} proposes DA-SpMMul, which comprises 8 implementations motivated by 3 orthogonal design principles; a heuristic adaptive selection mechanism based on LightGBM is then established, which is trained on features related to input data shapes and underlying GPU properties to select the best algorithm among all candidates. Efficient-GMS \cite{refs:dispatch:gatherscatter} optimizes the gather-matmul-scatter workload by training an XGBoost classifier to select between two fused variant dataflows. To offload GEMM workload to one of 3 different implementations, \cite{refs:dispatch:gemm} offline constructs a heuristic rule based on thresholds representing input data shapes. Similarly, \cite{refs:dispatch:adaptiveworkloadbalancing} empirically determine thresholds for input data dimensions and sparsity patterns to decide whether it will be beneficial to apply a combination of workload-balancing and/or parallel reduction optimizations.


\section{Performance Modeling}
\noindent

\subsection{Operator Description}

Although OSLO is defined on top of the HEALPix grid, the operation itself can be viewed as following the message passing paradigm. Therefore, it is not completely disconnected from graph convolutional operators used in the literature, yet it deviates significantly from the arbitrary sparse graphs usually targeted by generic GNN frameworks. In this section, we restate the operator from a graph-filtering
viewpoint in order to make explicit which structural assumptions are exploited by our
GPU implementation and which parts of the approach may transfer to other
regular or semi-regular graphs.

\paragraph*{Graph Construction} Given a HEALPix grid of resolution $r$, we proceed by defining the weighted undirected graph $G_r \left( \mathcal{V}, \mathcal{E}, \mathbf{A} \right)$ as follows: (1) the set of nodes $\mathcal{V} = \left\{ 0, 1, 2, \ldots, N_{\mathrm{pix}}-1 \right\}$, with $V = \left| \mathcal{V} \right| = N_{\mathrm{pix}}$, represents the  HEALPix pixel centers, (2) the set of edges is defined as $ \mathcal{E} = \left\{ (v, u) \;\; | \;\; \exists k: u \in \mathcal{N}_v(k) \right\}$ (in other words, an edge connects only the nodes that represent adjacent pixels), and (3) the weighted adjacency matrix $\mathbf{A} \in \mathbb{R}^{ V \times V}$, whose $u,v$ entry is the edge weight (or neighbor weight) $\mathbf{A}_{v,u} > 0$ if nodes $v,u$ are connected, $0$ otherwise (also see \cref{eqn:oslo_bib_def}). Note that \cite{refs:oslo_conv_paper} and subsequent works \cite{refs:oslo_spheredrunet, refs:oslo_ic}, simply use $\mathbf{A}_{v,u} = 1$ if pixels $u,v$ are neighboring, $0$ otherwise. Our consideration of the weighted adjacency matrix generalizes this by allowing the adoption of other popular edge weighting schemes \cite{refs:gsp}, \cite{refs:deepsphere}, \cite{refs:graph_based_classification}.

\paragraph*{OSLO as a Graph Filtering Operator} Now assume that the numbers of input and output features of the convolution operation are $F_{\text{in}}$ and $F{_{\texttt{{out}}}}$, and consider the input and output graph signals $\mathbf{X} \in \mathbb{R}^{V \times  F_{\text{in}}}$ and $\mathbf{Y} \in \mathbb{R}^{V \times  F_{\text{out}}}$. Also, let $\mathbf{\Theta}_k \in \mathbb{R}^{F_{\mathrm{in} } \times F_{\mathrm{out}}},\;k=0,1,\ldots,K$ denote the convolution filters. Here, $K$ denotes the number of ordered neighbor slots,
excluding the self-contribution. We retain $K$ as a general
parameter throughout the following derivations, although
this work considers the original $1$-hop OSLO operator
on HEALPix, for which $K=8$. Introducing the entries of $\mathbf{A}$ instead of the binary indicator weights, \cref{eqn:oslo_bib_def} is written as:

\begin{equation}
    \label{eqn:graph_conv_oslo}
    \mathbf{Y}_{v,:} = \mathbf{X}_{v,:} \mathbf{\Theta}_ 0+  \sum_{k=0}^{K-1} A_{v, \mathcal{N}_v(k)} \mathbf{X}_{\mathcal{N}_v(k),:} \mathbf{\Theta}_{k+1}
\end{equation}

To motivate the tensor-based implementation that will follow, consider the \textit{neighbors} matrix $\mathbf{N} \in \left\{0,1, 2, ..., V-1\right\}^{ V \times K}$ and the \textit{neighbor weights} matrix $\mathbf{\Omega} \in \mathbb{R}^{V \times K} $ with $\mathbf{N}_{v,k} = \mathcal{N}_v(k)$ and $\mathbf{\Omega}_{v,k}=\mathbf{A}_{v, \mathcal{N}_v(k)}$, where $v=0,1,...,V-1$ and $k=0,1,..,K-1$. Note that if a neighboring node is missing, the respective elements in both $\mathbf{N, \Omega}$ are set to zero. Representing the filter coefficients with $\mathbf{\Theta} \in \mathbb{R}^{(K+1) \times F_{\mathrm{in}} \times  F_{\mathrm{out}}}$, it follows:

\begin{equation}
\label{eqn:edge_vary_filter_oslo_matrices}
\mathbf{Y}_{v,:} 
= \mathbf{X}_{v,:}\mathbf{\Theta}_{0, :, :} + 
\sum_{k=0}^{K-1}\mathbf{\Omega}_{v,k} \mathbf{X}_{\mathbf{N}_{v,k},:} \mathbf{\Theta}_{k+1, :, :}
\end{equation}

Equivalently, for a specific output element $\mathbf{Y}_{v,o}$:

\begin{multline}
    \label{eqn:oslo_gconv}
    \mathbf{Y}_{v,o}=  \sum_{f=0}^{F_{\mathrm{in}}-1} \biggl( \mathbf{X}_{v,f}\mathbf{\Theta}_{0, f, o}  \\
+\sum_{k=0}^{K-1}\mathbf{\Omega}_{v,k} \mathbf{X}_{\mathbf{N}_{v,k},f} \mathbf{\Theta}_{k+1, f, o} \biggr)
\end{multline}

\paragraph*{Comparison with graph convolution} A $1-$hop graph convolutional filter, is expressed in the node domain as \cite{refs:graph_edge_filters}: $\mathbf{Y}_{v,:} = \mathbf{X}_{v,:} \mathbf{B}_ 0+  \sum_{u \in \Gamma_v} A_{v,u} \mathbf{X}_{u,:} \mathbf{B}_{1}$, where $\Gamma_v$ denotes the set of neighboring nodes of node $v$. The particular OSLO convolution operation can be derived by imposing one assumption, namely the structural requirement that the underlying graph admits a \emph{fixed and ordered} $1-$hop neighborhood. That is, each vertex $v$ has at most $K$ neighbors that can be assigned to slots $k=0,\ldots,K-1$, where each slot has a consistent meaning across the graph, such as a local orientation or stencil direction. This condition permits the following simplifications: (1) the unordered neighbor traversal $\sum_{u \in  \Gamma_v}$ can be replaced by the ordered sum: $\sum_{k=0}^{K-1}$ with $u=\mathcal{N}_v(k)$, and (2) the single hop-wide filter coefficients $\mathbf{B}_0, \mathbf{B}_1$ of the standard graph convolution can be replaced by slot-specific coefficients $\mathbf{\Theta}_k$, leading to the expressive form of \cref{eqn:graph_conv_oslo}. Note that in principle, the assumption that the graph admits consistent neighborhood ordering allows the participating $K$ slots in \cref{eqn:edge_vary_filter_oslo_matrices} to include nodes from higher-order neighborhoods. For the remainder of this work, $K$ will refer to the restricted $1-$ hop case of the OSLO definition \cref{eqn:oslo_bib_def}, unless explicitly stated otherwise.

\paragraph*{Comparison with planar 2D convolution} The OSLO operator in \cref{eqn:oslo_bib_def,eqn:oslo_gconv} aggregates information over $1+K=9$ nodes, similar to a local stencil 2D convolution with a $3 \times 3$ kernel. Nevertheless, the two operations differ in significant ways. In a planar 2D setting, the neighborhood of each pixel is defined implicitly by fixed Cartesian offsets (the neighbors are queried in all positions using the same relative addresses), whereas a HEALPix neighborhood is defined explicitly by a lookup table $\mathbf{N}_{v,k}$, making neighbor accesses irregular gather operations rather than fixed-stride Cartesian loads. Additionally, each ordered HEALPix edge is associated with a scalar interpolation weight $\mathbf{\Omega}_{v,k}$ on top of the filter coefficients, making the operator dependent on topology reads and edge-weight reads.

\paragraph*{Extensions and generalizations} While \cref{eqn:oslo_bib_def,eqn:graph_conv_oslo} define the OSLO operator as the $1-$hop message passing aggregation of each node, the properties of HEALPix and \cite{refs:graph_edge_filters} provide a method of extending the support to $n-$hop neighborhood. However, this increases the storage requirements of the respective lookup tables (see also \cref{sec:oslo_basics}), therefore in this work we focus mainly on the $1-$hop case, but the approaches we present can be generalized. Finally, the principles considered in this work apply to graph operators that can be written in a fixed-size ordered-neighbor form, including regular and semi-regular grids, spherical pixelizations and structured meshes with consistent local ordering. Graphs with arbitrary, highly variable degree or no semantic edge ordering do not directly fit this form without additional preprocessing.

\subsection{Analytical Performance Modeling}

Assume that $\mathbf{X}, \mathbf{Y}, \mathbf{\Omega}, \mathbf{W}$ are stored in single precision floating-point, FP32, while $\mathbf{N}$ is stored in standard 32-bit integers.

For each output element \(\mathbf{Y}_{b,v,o}\), the self contribution requires one
multiplication and one accumulation for every input channel. Each ordered
neighbor contribution requires two multiplications and one accumulation: one
multiplication by the channel weight, one multiplication by the edge weight, and
one accumulation. Thus, for each input channel the cost is $2+3K$ FLOPs, and
the total arithmetic work is
\begin{equation}\label{eqn:flops_total}
    W_{\mathrm{OSLO}}
=
(3K+2)VF_{\mathrm{in}}F_{\mathrm{out}}.
\end{equation}

In terms of the memory traffic associated with the OSLO operator, we will derive a simplified estimation based on the number of bytes that must be transferred from and to the main memory under ideal reuse with no redundant loads. In other words, our logical byte model assumes infinite cache size and is only used as a structural proxy for qualitative analysis of the design space, by counting the raw tensor footprint required by the operator:

\begin{align}\label{eqn:bytes_total}
\begin{split}
          Q_{\mathrm{{OSLO}}} &= Q_{\mathrm{{Read}}} + Q_{\mathrm{Write}} \\
        &=Q_{\mathbf{X}} + Q_{\mathbf{\Theta}} + Q_{\mathbf{\Omega}} + Q_{\mathbf{N}} + Q_{\mathbf{Y}} \\
        &=4VF_{\mathrm{in}} + 4(K+1) F_{\mathrm{in}}F_{\mathrm{out}}  + 8VK + 4VF_{\mathrm{out}}  
\end{split}
\end{align}

Thus, the arithmetic intensity $I_{\mathrm{{OSLO}}}$ of the OSLO operator is estimated as the computation-to-memory ratio (see Eq. \ref{eqn:ai_def}):
\begin{equation} \label{eqn:ai_calc}
    I_{\mathrm{{OSLO}}} \left( V, F_{\mathrm{in}}, F_{\mathrm{out}}\right) = \frac{W_{\text{OSLO}}}{Q_{\text{OSLO}}}
\end{equation}

We will use \cref{eqn:ai_calc} to guide the organization of the empirical performance space. More concretely, arithmetic intensity-motivated modeling allows the characterization of the various channel configurations in the $F_{\mathrm{in}}F_{\mathrm{out}}$ plane in terms of how compute scales relative to data volume.

It is important to stress that this simplified cost model merely reveals qualitative regimes in the parameter space that present different attributes and potentially lead to different optimization approaches. It does not produce exact theoretical boundaries, as it fails to capture the total memory hierarchy traffic. Indeed, the actual L2 traffic can be substantially higher due to cache-mediated reuse, eviction, and implementation-specific access patterns, providing a clear benefit.

\subsection{Operator Parameter Space Characterization}
\label{sec:ai_characterization}

We will assess the OSLO operator from two perspectives, that is, both from the exact operations it involves as well as from the computation-to-memory modeling point of view. This will enable us to derive interpretable insights, in contrast to treating this as a mere black-box optimization.

\paragraph*{Operational Anatomy of OSLO Operator} From \cref{eqn:oslo_gconv}, it is evident that an OSLO computation involves:
\begin{itemize}
    \item the $\sum_{f}^{F_{\mathrm{in}}}$ term, which, for large values of $F_{\mathrm{in}}$ behaves as a \emph{reduction} operation. It is known \cite{refs:gpu_reduction, refs:gpu_reduction_mm} that due to their sequential nature, such operations can be difficult to parallelize.

    \item The term $\mathbf{X}_{\mathbf{N}_{v,k}, f}$, in which the matrix $\mathbf{X}$ is indexed by the array $\mathbf{N}_{v,k}$ for fixed $v$ and varying $k$. This arbitrary indexing scheme is a \emph{gather} operation and can lead to suboptimal memory access patterns in multiprocessor programming \cite{refs:gpu_gather}.
\end{itemize}

\begin{figure}[h]
  \centering
  \includegraphics[width=\linewidth]{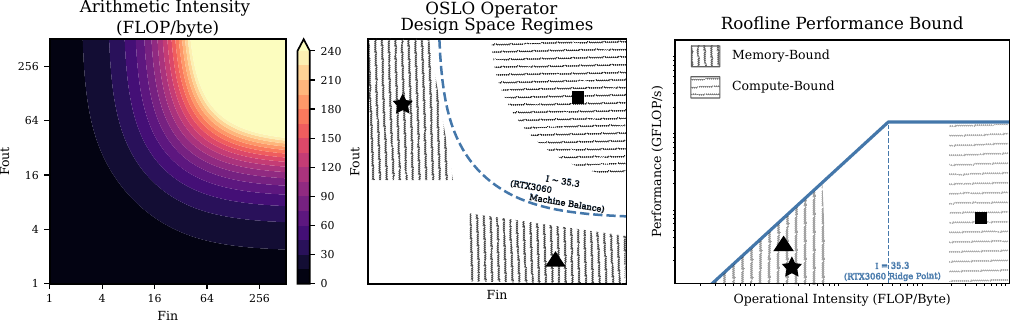}
  \caption{Arithmetic Intensity-motivated Performance Analysis of OSLO operator. (Left) Contour plot of $I_{\text{OSLO}}$ (\cref{eqn:ai_calc}) with respect to $F_{\mathrm{in}}, F_{\mathrm{out}}$ for a HEALPix graph of resolution $r=5$ ($V=12,288$ nodes). (Middle) Partition of the operator design space into 3 regions; the \emph{output-expansion} regime $\bigstar$ (small $F_{\mathrm{in}}$, large $F_{\mathrm{out}}$), the \emph{input-reduction} regime $\blacktriangle$(large $F_{\mathrm{in}}$, small $F_{\mathrm{out}}$), and the \emph{large-channel} regime $\blacksquare$ (large $F_{\mathrm{in}}, F_{\mathrm{out}}$). (Right) Roofline bound analysis of the operator regimes.}
  \label{fig:ai_regimes}

\end{figure}

\paragraph*{Workload modeling of OSLO operator} For a given HEALPix graph $G_r$ ($V$ is fixed), the simplified arithmetic intensity model of \cref{eqn:ai_calc} is a function of the input and output channels, $F_{\mathrm{in}}, F_{\mathrm{out}}$, respectively. In the contour plot of $I_{\mathrm{{OSLO}}} \left( F_{\mathrm{in}}, F_{\mathrm{out}}\right)$ in \cref{fig:ai_regimes}, it is evident that the calculated arithmetic intensity increases when $F_{\mathrm{in}}, F_{\mathrm{out}}$ are both sufficiently large. Note that each contour is the iso-intensity curve of points of constant calculated intensity. If we consider a particular multicore architecture system, then the contour that corresponds to its ridge point naturally operates as a logical boundary between memory-bound and compute-bound regions in the $F_{\mathrm{in}} F_{\mathrm{out}}$ plane.

Indeed, the respective contour partitions the $F_{\mathrm{in}}F_{\mathrm{out}}$ plane into 2 regions, mapping each to the Memory-Bound and Compute-Bound areas of the standard roofline representation in \cref{fig:ai_regimes}. This indicates the first distinct regime of interest, marked by the $\blacksquare$ symbol in \cref{fig:ai_regimes}: it is the Compute-Bound regime of the OSLO operator, when both $F_{\mathrm{in}}$ and $F_{\mathrm{out}}$ are sufficiently large. 
When at least one of $F_{\mathrm{in}}, F_{\mathrm{out}}$ is sufficiently small, the computation is then placed the Memory-Bound regime . Motivated by the insight that $F_{\mathrm{in}}$ controls the reduction aspect of the operator, we proceed into further distinguishing two Memory-Bound sub-regimes, marked by the symbols $\blacktriangle, \bigstar$.

Summarizing, for a given HEALPix graph $G_r$, the regimes of interest are noted in \cref{tab:ai_regimes}:

\begin{table}[h]

\begin{center}

  \caption{Arithmetic Intensity Regimes}
  \label{tab:ai_regimes}
  \begin{tabular}{ccccll}
  \hline
    Regime & $F_{\mathrm{in}}$ & $F_{\mathrm{out}}$ & Symbol & Bound \\

    \hline
    
    \emph{Output-expansion} & small & large & $\bigstar$ & Memory \\
    \emph{Input-reduction} & large & small & $\blacktriangle$ & Memory \\
    \emph{Large channel} & large & large & $\blacksquare$ & Compute \\

    \hline
\end{tabular}
\end{center}
\end{table}

It is crucial to note at this point that these regimes are structural indicators of the behavior of the operator, rather than precise predictors of exact boundaries. In practice, this model is useful for illustrating that the operator becomes increasingly compute-dominated as channel dimensions grow. Hence, we derive an additional important insight: no single implementation can be universally optimal, because it cannot be best across all regimes simultaneously.


\section{Proposed GPU Backend Design}
\label{sec:impl}

\subsection{Baseline Implementation: Element-parallel kernel}
\label{sec:impls:direct}

We first implement a direct fused \emph{element-parallel} kernel as a simple
baseline. The kernel assigns one thread to one output element
\(\mathbf{Y}_{v,o}\). Each thread evaluates the self contribution and all
\(K\) ordered-neighbor contributions, performing the full weighted reduction
over \(F_{\mathrm{in}}\) locally. Thus, the kernel follows the OSLO definition
directly (\cref{eqn:oslo_gconv}) while fusing neighbor lookup, neighbor weighting, multiplication by the
slot-specific filter coefficients, input-channel reduction, and output writeback
into a single kernel launch. This avoids
materializing intermediate gathered or weighted tensors, but it also does not
benefit from highly tuned library GEMM routines. We therefore use it as a diagnostic fused baseline rather than as the expected fastest implementation. The baseline exploits only output-element parallelism across \((v,o)\), and can become inefficient when \(F_{\mathrm{in}}\) is large or when neighboring outputs repeatedly read overlapping input features.

\subsection{Output-expansion regime: Halo kernel}

\begin{figure*}[!t]
  \centering
  \includegraphics{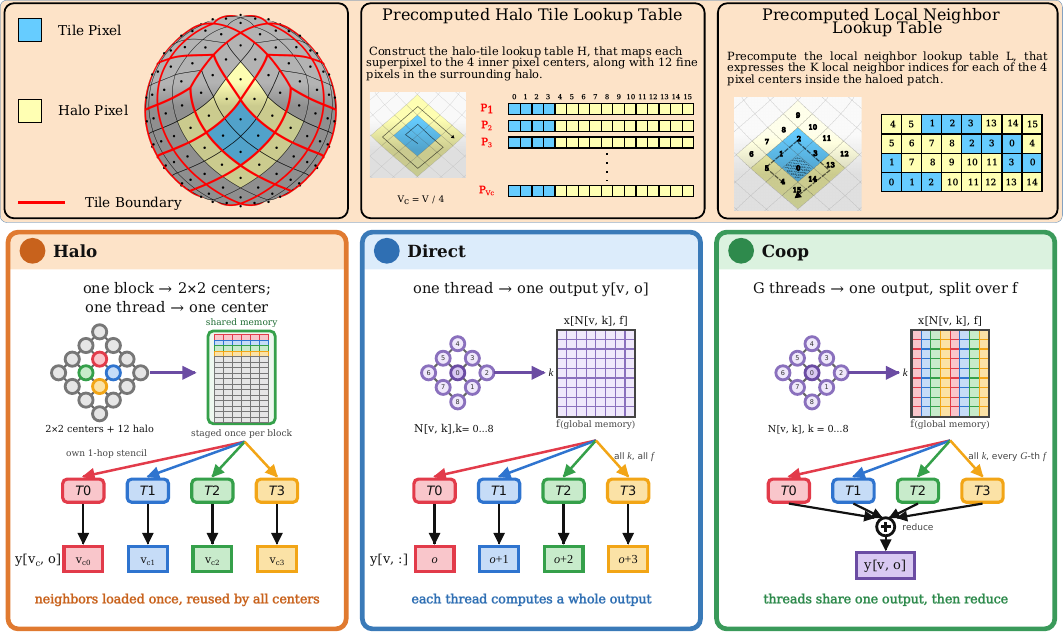}
  \caption{
    (Top) Tiled OSLO convolution in the output-expansion channel regime. The HEALPix graph
    is partitioned into non-overlapping tiles, each containing four center nodes.
    For each resolution, the halo-tile lookup table \(H\) and the local-neighbor
    lookup table \(L\) are precomputed from the HEALPix topology. The table \(H\)
    maps each tile to the required center and halo nodes, and \(L\) expresses the
    ordered OSLO neighbors of each center node as local indices inside the haloed
    tile. 
    (Below) Thread mapping for the fused OSLO GPU backends. Element-parallel computes one
    output element $\mathbf{Y}_{v,o}$ per thread. Cooperative execution uses multiple
    threads for the same output element and reduces their partial sums. Halo-tiled
    execution stages a small HEALPix patch in shared memory and reuses the loaded
    neighbor features across multiple center vertices.
    }
  \label{fig:impl:halo}
\end{figure*}

As shown previously, in the output-expansion regime (\cref{tab:ai_regimes})  the OSLO operator is memory-bound. This fact dictates that the implementation design should be guided by data reuse and memory access optimization. Common approaches include: \emph{kernel fusion}, which keeps intermediate results in on-chip memory rather than materializing them in global memory, and \emph{cache-aware tiling}, through staging reusable data in the \emph{shared-memory} of the device. Specifically, we adopt the 2D tiled convolution paradigm of \cite{refs:impl:programming_massive,refs:impl:programming_cuda}. The grid is partitioned into non-overlapping \emph{tiles}, and the input required for each tile comprises exactly the tile nodes themselves (also called \emph{center nodes}), together with the neighboring nodes of the surrounding \emph{halo} region. In this setting, each thread block cooperatively stages the haloed tile in shared memory, and a subset of its threads computes the convolution outputs for the center nodes in parallel. The same principles are adopted in the design of our \emph{Tiled (or Halo) OSLO} variant for the HEALPix, targeting the output-expansion channel regime, and presented in \cref{fig:impl:halo}. 

\paragraph*{Partition into tiles} We proceed to describe a partition of a HEALPix graph $G_r$, $r \geq 1$. Consider the coarser graph $G_c = G_{r-1}$, containing $V_c= V/4$ nodes enumerated with the NESTED ordering scheme \cite{resfs:healpix_paper}. The hierarchical nature of HEALPix defines a "1-to-1" mapping between each coarse node (superpixel) $q=0,1,...,V_c-1$ of $G_c$ and the 4 subdivision child nodes $4q, \ldots,4q+3$ of $G_r$. So $G_r$ can be partitioned into $V_c=V/4$ non-overlapping tiles $T_q$ of size $C=4$ center nodes, defined as:
\begin{equation}
    T_q = \left\{ 4q, 4q+1, 4q+2, 4q+3\right\}
\end{equation}
The corresponding halo patch $P_q$ for the $1-$hop OSLO operator comprises all nodes participating in the computation:
\begin{equation}
    P_q = T_q \cup \left\{ \mathbf{N}_{v,k}\;|\;v\in T_q,\;k=0, \ldots, K-1 \right\}
\end{equation}
By imposing an order on the $C=4$ center and $12$ halo nodes of $P_q$ (\cref{fig:impl:halo}) we obtain the \emph{halo tile lookup table} $\mathbf{H}_r \in \left\{ 0,1,...,V-1 \right\}^{V_c \times 16}$ .

\paragraph*{Local indexing scheme} Note that in rectangular grids, which is the case of the standard tiled 2D convolution algorithm described previously, the index of each center node straightforwardly determines the indices of neighboring nodes as well. In contrast, in generic graphs the nodes are enumerated arbitrarily, therefore, preserving the local neighbor indexing information in the scope of each tile (indices $\left\{ 0, 1,...,15\right\}$) is non-trivial. Since each row of the matrix $\mathbf{H}_r$ has been ordered following the same consistent convention, this allows the precomputation of the \emph{local neighbor lookup table}, $\mathbf{L} \in \left\{ 0,1 \ldots ,15 \right\}^{4 \times K}$. The $i-$th row of $\mathbf{L}$ (where $i=0,1,2,3$) represents the ordered set of $K$ neighbors of tile node \#$i$, arranged by the standard HEALPix neighbor ordering, and expressed in the haloed tile-local indexing, see \cref{fig:impl:halo} (top). Since $\mathbf{L}$ is precomputed once per resolution level, it can be stored in the fast-access, read-only \emph{constant memory} of the GPU, to facilitate faster indexing.

\paragraph*{Caching into shared memory} Consider a grid of $V_c$ blocks, each containing $16$ threads. Block $i$, where $i\in \left\{0,1,2,...,V_c -1 \right\}$ is assigned the haloed tile associated with superpixel $i$. The threads of that block cooperatively load into the shared memory the $16$ elements of the input graph signal at the positions indicated by the row $\left[ \mathbf{H}_r\right]_{i, \; :} $, \cref{fig:impl:halo} (Step 1).

\paragraph*{Parallel OSLO computation} Only a subset of the aforementioned threads remain active moving forward, the 4 threads that are assigned to the 4 center tile nodes. Each such thread operates in parallel, obtains the local neighbor index information from the respective row of $\mathbf{L}$, retrieves the respective input signal values from the staged haloed tile and performs the calculation. Finally, these threads write the computed results back to global memory.

The preceding description is a simplified representation meant to illustrate the functionality of the Halo kernel, and several implementation details have been omitted for clarity purposes. The filter coefficients $\mathbf{\Theta}$ are not staged to shared memory, as their access pattern is expected to be served by the L2 cache. The neighbor weights $\mathbf{\Omega}$ are also read directly from global memory, since each entry is used only once in the computation. Additionally, each thread computes multiple output channels of its assigned node. This approach leverages the on-chip registers, offloads more parallel work to each thread and can lead to increased performance even at the expense of reduced occupancy \cite{ref:impl:programming_volkov_occupancy}.

Finally, the approach presented in this section can be extended for multi-hop kernels, following the significant adjustment that the respective lookup tables will  differ in dimension sizes. The number $C$ of nodes in a tile can also vary, but  partitioning  $G_r$ into proper-sized tiles is non-trivial.

\subsection{Input-reduction regime: Cooperative kernel}

In this regime, a direct element-parallel-like mapping becomes less suitable. Indeed each such thread would have to perform a long serial reduction over $F_{\mathrm{in}}$, while at the same time the number of independent output elements is limited by the smaller $F_{\mathrm{out}}$ values. Therefore, we distribute the reduction across multiple threads by employing cooperative groups of threads \cite{refs:impl:programming_cuda}, exposing additional parallelism across the input-channel dimension.

More specifically, each block contains a fixed number of threads, and is partitioned into smaller cooperative groups of size \(G\). Each such group is responsible for one pair \((v,o)\). Let \(g\) denote the lane of a thread inside its cooperative group. For the self term, the thread processes input channels $f = g,\; g+G,\; g+2G,\ldots$ and accumulates the corresponding products locally. The same strided assignment is then repeated for every neighbor slot. After all self- and neighbor- contributions have been accumulated, the group performs an intra-group sum reduction. Finally, the first thread of the group writes the resulting scalar to \(\mathbf{Y}_{v,o}\). 

The cooperative group size \(G\) is a tunable implementation parameter, depending on $F_{\mathrm{in}}$ and the target GPU. Smaller groups allow more independent output elements to be processed per block, whereas larger groups provide more parallelism for the reduction over \(F_{\mathrm{in}}\). In our experiments (\cref{sec:results}) we evaluated a small set of values, such as \(G \in \{4,8,16,32\}\) and empirically arrived at the conclusion that for the problem sizes examined, the $G=4$ case is the most competitive kernel. We will refer to this specific instance as \emph{Coop-4}. In the dispatch mechanism described later, different cooperative group sizes are treated as separate candidate kernels.

\Cref{fig:impl:halo} summarizes the thread-level work assignment in the fused OSLO kernels.

\subsection{Large channel regime: GEMM implementation}

As described in \cref{sec:ai_characterization}, when both $F_{\mathrm{in}}, F_{\mathrm{out}}$ are sufficiently large, the operator becomes compute-bound, that is, its performance is dominated by arithmetic pipeline throughput. For this reason, it is beneficial to leverage mature and highly optimized library implementations, such as cuBLAS \cite{ref:impl:cublas}, CUTLASS \cite{ref:impl:cutlass}, cuDNN \cite{ref:impl:cudnn}. In addition, specialized Tensor Cores \cite{ref:impl:nvidia_tensor_cores} have enabled substantially increased throughput in general matrix multiplication (GEMM) and convolution workloads. Therefore, we make the design choice to offload the computation in this regime to PyTorch tensor primitives \cite{refs:impl:pytorch}, rather than custom low-level kernels. These operations can be expressed and handled by ATen, PyTorch's device-agnostic core C++ tensor library, which dispatches the computational load to the appropriate backend (device-specific) implementations, which in turn may use optimized vendor libraries where applicable \cite{refs:impl:aten}.

\begin{algorithm}[h]
   \caption{Dense-matrix OSLO forward backend (GEMM)}
   \label{alg:gemm_backend}
   \begin{algorithmic}[1]
   \REQUIRE Input features \(\mathbf{X}\); kernel weights \( \mathbf{\Theta}\); neighbor lookup \( \mathbf{N}\); neighbor weights \(\mathbf{\Omega}\)
   \ENSURE Output features \( \mathbf{Y}\)

   \STATE \textit{Self contribution.}
   \STATE \( \mathbf{Y} \leftarrow \mathbf{X} \mathbf{\Theta}_0\)

   \STATE \textit{Neighbor contributions.}
   \FOR{\(k = 0\) to \(K-1\)}
       \STATE \(\mathbf{u} \leftarrow \mathbf{N}_{:,k}\)
       \STATE \(\mathbf{G}_k \leftarrow \mathrm{gather}(\mathbf{X}, \mathbf{u})\)
       \STATE \(\mathbf{Z}_k \leftarrow \mathbf{\Omega}_{:,k}\odot \mathbf{G}_k\)
       \STATE \(\mathbf{P}_k \leftarrow \mathbf{Z}_k \mathbf{\Theta}_{k+1}\)
       \STATE \( \mathbf{Y} \leftarrow \mathbf{Y} + \mathbf{P}_k\)
   \ENDFOR
   \end{algorithmic}
\end{algorithm}

In the description of the GEMM-based implementation in Algorithm \ref{alg:gemm_backend}, it is noted  that \( \mathbf{G}_k, \mathbf{Z}_k\in\mathbb{R}^{ V\times F_{\mathrm{in}}}\) and
\( \mathbf{P}_k\in\mathbb{R}^{ V\times F_{\mathrm{out}}}\).


\section{Adaptive OSLO Backend Selection}
\label{sec:adaptive_selection}

\subsection{Overview}

Let $\mathcal{K} = \{ \mathrm{Halo},\mathrm{Coop}\text{-}4,\mathrm{GEMM}\}$ denote the portfolio of available implementations for the OSLO operator. For each \emph{benchmark configuration} $c = \left( V, F_{\mathrm{in}}, F_{\mathrm{out}}, g\right)$ on a specific GPU $g$, we measure the runtime $T_k(c)$ of each implementation $k\in \mathcal{K}$. The best performing kernel (\emph{oracle kernel}) will be denoted by $k_*(c)$, and the \emph{oracle runtime} as $T_*(c) = T_{k_*}(c)$. A trainable algorithm selector $s_\theta :  \mathcal{C} =\left\{ c \right\} \longrightarrow \mathcal{K}$ that estimates the best performing implementation for a given configuration. is fitted on benchmark configurations. As no standard testbed exists for this operator (similar to SuiteSparse \cite{refs:code:suitesparse} for the general sparse operations), the generation of the configuration set $\mathcal{C}$ is described in \cref{sec:results}.

\subsection{Approach: LightGBM-based Black-Box Selector}

As a reference selector baseline, a simplified version of the classifier illustrated in \cite{@refs:dispatch:sparsematmul} is implemented. The selector model is based on LightGBM \cite{refs:dispatch:lightgbm}, and similar to \cite{@refs:dispatch:sparsematmul} it operates on data features, namely the dimensions $V, F_{\mathrm{in}}, F_{\mathrm{out}}$ in our case. This approach has the advantage that it can potentially represent highly irregular decision boundaries with the caveat that it requires a densely benchmarked grid of configurations.

\subsection{Proposed approach: Speed-oriented Regime-Space Selector (RSS-speed)}

\paragraph*{Motivation} Based on the extensive intensity-based model we derived in \cref{sec:ai_characterization} and empirically verified in \cref{sec:results_kernel_regimes}, we propose using the performance model to influence the dispatching algorithm itself. We develop a low-overhead decision rule, that is deployment-friendly and can be competitive to the Black-Box Selector under limited resource budgets.

\paragraph*{Model Architecture.} Given a configuration $c$, $s_\theta(c) = \text{GEMM}$ when the arithmetic intensity is sufficiently higher than the machine balance of the device $g$, or even when $F_{\mathrm{in}}, F_{\mathrm{out}}$ are sufficiently large even for small problem sizes. Otherwise, we approximate the empirical boundary between the Halo and Cooperative regimes, by fitting a straight line in the log-channel space (\cref{fig:exp:kernel_winners}). Define $x=\log_2 F_{\mathrm{in}}$, $y=\log_2 F_{\mathrm{out}}$, $z=\log_2 V $ and let $p=x+y$ and $q=y-x$ represent the logarithmic channel product and the logarithmic channel imbalance, respectively. If we denote the normalized arithmetic intensity of a configuration $c$ on a device $g$ as $    \widetilde{I}(c)=I_{\text{OSLO}} (V, F_{\mathrm{in}}, F_{\mathrm{out}})/I_{\text{g, ridge}}$, then the selector is given by the following ordered rule:

\begin{equation}
\label{eqn:rss_formula}
    s_{\theta}(c)=
\begin{cases}
    \mathrm{GEMM},
        &
        \log_2 \widetilde{I}(c) \ge \tau_I+\eta_V z,\ \text{or} \\ & \ \log_2 p \ge \delta_0+\delta_V z +\delta_q |q| ,
    \\
    \mathrm{Halo},
        &
        x \le \alpha+\beta y+\gamma z+\kappa_p p,
    \\
    \mathrm{Coop}\text{-}4,
        &
        \text{otherwise}.
\end{cases}
\end{equation}

The learnable parameter vector is:
\begin{equation*}
    \theta = \left[ \tau_I, \eta_V, \delta_0, \delta_V, \delta_q, \alpha, \beta, \gamma, \kappa_p\right]^T
\end{equation*}

\paragraph*{Objective function and optimization} Exact winner classification accuracy can be misleading for two reasons. First, different implementations can have very similar runtimes at ties. Second, an algorithm selection classifier achieving high accuracy can still be catastrophically incorrect in some cases (i.e. even small numbers of mistakes can produce large slowdowns). For this reason, we define the per-classification \emph{regret} relative to the oracle as $R_\theta (c) = T_{s_\theta(c)} (c) / T_*(c)$. Note that $R_\theta(c) = 1$ means that the selector chooses the oracle algorithm; $R_\theta(c) = 1.1$ means that the selected implementation is $10\%$ slower than the oracle. Thus, regret reduces the potential over-penalizing relatively harmless choices, in contrast to the exact classification accuracy. Moving forward, we propose using the following robust aggregate of log-regret:
\begin{multline}
    \label{eqn:rss_log_regret_loss}
J(\theta)
=
\frac{1}{|\mathcal{C}_{\mathrm{train}}|}
\sum_{c\in\mathcal{C}_{\mathrm{train}}}
\log R_\theta(c)
+
\lambda_{95} Q_{0.95}(\{\log R_\theta(c)\}) \\
+
\lambda_{99} Q_{0.99}(\{\log R_\theta(c)\})
+
\lambda_{\max}
\max_{c\in\mathcal{C}_{\mathrm{train}}}
\log R_\theta(c)
\end{multline}

where \(Q_{0.95}\) and \(Q_{0.99}\) denote empirical quantiles over the training
configurations and \(\lambda\) controls the
penalty on tail regret. The model in \cref{eqn:rss_formula} is fitted on the benchmarked configuration set $\mathcal{C}_{\mathrm{train}}$, through the optimization problem $\theta_\star = \arg \min J(\theta)$. In our experiments, we used the differential evolution optimization process  \cite{refs:dispatch:differential_evolution}.

\subsection{Temporary Memory Model and Memory-Aware Dispatching}

The RSS-speed dispatcher selects the fastest backend for a given set of input dynamics. However, backend choice also changes the amount of temporary memory materialized during evaluation, therefore we augment the selection rule with a temporary-memory model for the GEMM backend and use it to define a memory-constrained dispatch mode.

Referring to Algorithm \ref{alg:gemm_backend}, the worst-case temporary memory allocation occurs if both tensors of either pair $ \mathbf{G}_k, \mathbf{Z}_k$ or $\mathbf{Z}_k , \mathbf{P}_k$ reside on the global memory. Hence:
\begin{equation}
    \label{eqn:mem_temp_gemm}
    \widehat{M}_{\mathrm{tmp,GEMM}} = 4V \max\left(
        2F_{\mathrm{in}},
        F_{\mathrm{in}}+F_{\mathrm{out}}
        \right).
\end{equation}

The fused backends Halo and Coop do not materialize $\mathbf{G}_k$, $\mathbf{Z}_k$, or $\mathbf{P}_k$ as global
tensors, as they accumulate directly into the output. Their backend-local temporary
allocation is therefore treated as negligible relative to the output tensor.

\begin{figure}[h]
    \centering
    \includegraphics[width=\linewidth]{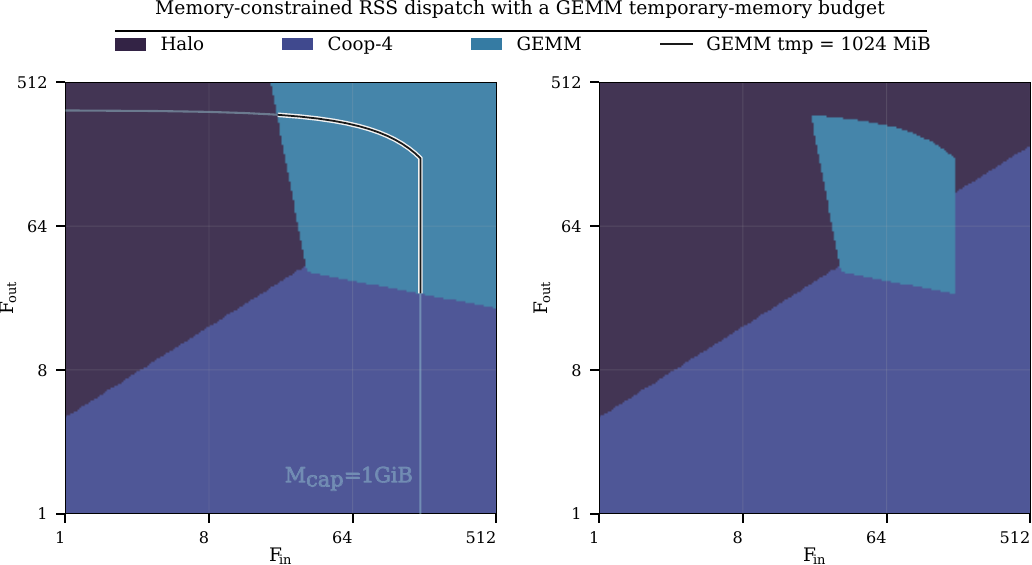}
    \caption{
    Memory-constrained RSS dispatch with a GEMM temporary-memory threshold.
    The left panel shows the RSS-speed regions together with the
    GEMM temporary-memory threshold for a budget of \(M_{\mathrm{cap}}=1024\) MiB. The threshold
    is emphasized where it intersects the RSS-speed GEMM region and faded
    elsewhere. The right panel shows the resulting RSS-memory selector after GEMM
    is retained only where its estimated temporary allocation satisfies the
    budget; elsewhere the dispatcher falls back to the fused Halo/Coop decision.
    }
    \label{fig:rss_memory_dispatch}
\end{figure}

In practice, the memory-constrained selector, denoted by RSS-memory, first applies the RSS-speed rule. If the selected backend is not GEMM, the decision is unchanged. If GEMM
is selected, the estimate \(\widehat{M}_{\mathrm{tmp,GEMM}}\) is compared against
the scratch-memory budget \(M_{\mathrm{cap}}\). When the estimate exceeds the budget, GEMM is
removed from the candidate set and the selector falls back to the fastest fused
backend. \Cref{fig:rss_memory_dispatch} visualizes the effect of the temporary-memory constraint on the RSS-speed dispatcher, and reveals that the admissible GEMM region is substantially smaller than the speed-oriented one for this resolution and budget.

\section{Results}
\label{sec:results}

\subsection{Evaluation Framework}
\noindent
\paragraph*{Platform} We develop the functionality as a PyTorch 2.7.1 C++ operator, under CUDA 11.8 backend. The experiments are carried out on an NVIDIA RTX3060 Ampere (Compute Capability 8.6), 12 GiB. Performance metrics are collected using the Nsight Compute tool \cite{refs:code:nvidia_nsight_compute}.

\paragraph*{Baselines} To the best of our knowledge, no specialized GPU implementation of the
OSLO operator, nor a vendor library providing one, is available.
We therefore choose to use the GEMM backend of \cref{sec:impl}
as the primary baseline, as it follows directly from the operator
definition using dense matrix multiplication. Because it is also
a member of the oracle portfolio, the oracle speedup over GEMM
is at least one by construction; the comparison measures what the
specialized kernels add to a dense-matrix implementation.
In the profiling experiments where applicable, the fused Direct kernel serves as an
additional baseline, separating the effect of the specialized
execution strategies from the effect of fusion itself.
All implementations were verified against the PyTorch implementation
of the original repository~\cite{refs:code:oslo}, which we use only as
a numerical reference for correctness checks.

\paragraph*{Evaluation Setup} We conducted kernel-benchmarking experiments for the implementation portfolio of $\mathcal{K} = \left\{ \text{Halo, Coop-4, GEMM} \right\}$ (where $\text{Coop-4}$ denotes the Cooperative kernel variant with group size empirically set to $4$ threads) on HEALPix graph resolutions  of $r=1,2,...,8$, by sampling the channel space under the configuration:
\begin{multline}
\label{eqn:results:finfout_configs_defn}
\mathcal{C} = \Bigl\{ ( V , F_{\mathrm{in}}, F_{\mathrm{out}} ) \;|\;  V=12\cdot 2^{2r}\;\;(r=1,2,...,8), \\ \left( F_{\mathrm{in}}, F_{\mathrm{out}} \right) \in \left\{ 1, 3, 8, 16, 32,64,128,256,512\right\}^2 \Bigr\}
\end{multline}

This choice is based on three reasons: first, this set is representative of the channel configurations in many CNN architectures \cite{refs:code:resnets}; second, \cref{eqn:ai_calc} indicates that $\mathcal{C}$ is sufficient for the qualitative regimes to be observed, and third, it ensured that no OOMs occurred, so execution information for all implementations was available. Each backend implementation is exercised, and each reported metric is averaged over 20 executions, after 10 warmup iterations. Note that the Machine Balance of the NVIDIA RTX3060 GPU is $I_{g,\mathrm{ridge}}=12.74~\text{(TFLOP/s)}/360~\text{(GB/s)}\approx35.4$~FLOP/byte based on the device specifications datasheet.

\subsection{Oracle Kernel Regimes}
\label{sec:results_kernel_regimes}

\begin{figure}[h]
  \centering
  \includegraphics[width=\linewidth]{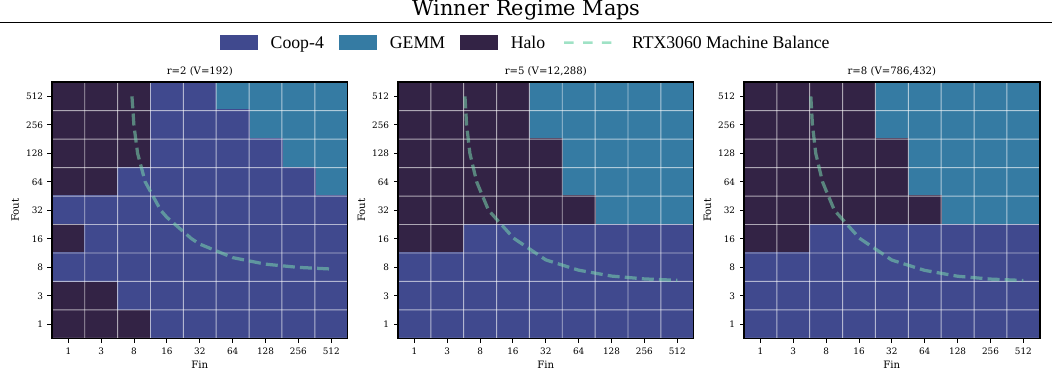}
  \caption{
Fastest implementation across the \((F_{\mathrm{in}},F_{\mathrm{out}})\) channel plane on the
RTX3060 for representative HEALPix resolutions. Each cell shows the measured
fastest kernel among Halo, Coop-4, and GEMM. The dashed curve shows the RTX3060
machine-balance contour used as a reference for the arithmetic-intensity model.
  }
  \label{fig:exp:kernel_winners}
\end{figure}

For each configuration $c =  \left(V, F_{\mathrm{in}}, F_{\mathrm{out}} \right) \in \mathcal{C}$ we report the oracle kernel $k_\star(c) = \arg \min _{k \in \mathcal{K}}T_k(c)$. \Cref{fig:exp:kernel_winners} shows the benchmarked $F_{\mathrm{in}}F_{\mathrm{out}}$ planes, for $r=2,5,8$. No single backend is optimal across the entire configuration space, as three distinct regions are formed, where each region corresponds to a certain implementation being optimal over the underlying configuration. These are consistent with the qualitative regimes predicted in \cref{sec:ai_characterization}: Halo for the output-expansion regime, Coop-4 for the input-reduction regime, and GEMM for the large channel regime. The latter lies beyond the ridge curve $I = I_{g,\mathrm{ridge}}$ marked in the same figure, consistent with a Compute-Bound regime. Moreover, the same qualitative regions appear across the measured resolutions, although the boundaries do shift with $r$. Specifically, the boundary between Halo and Coop-4 is less clear for small graph sizes, likely due to runtimes being dominated by execution overhead.

\subsection{Speedup over Baselines}

\begin{figure}[h]
  \centering
  \includegraphics[width=\linewidth]{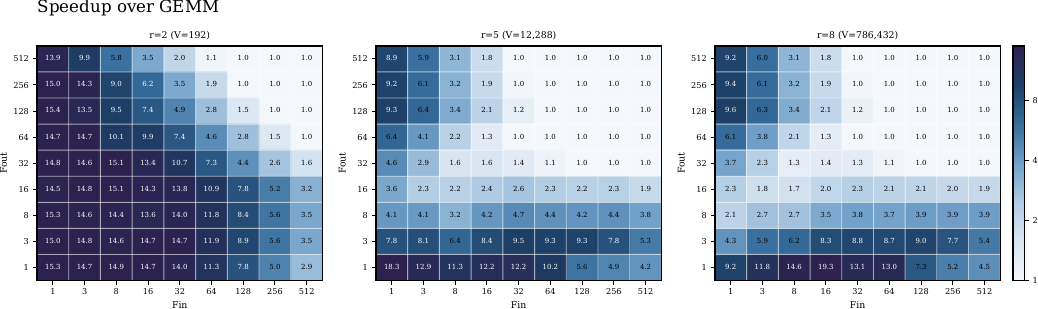}
    \caption{
    Speedup maps for the oracle OSLO portfolio on the RTX3060.
    Each cell shows the speedup over the GEMM baseline, obtained by selecting the fastest implementation
    among Halo, Coop-4, and GEMM for a fixed
    \((F_{\mathrm{in}},F_{\mathrm{out}})\) configuration, \(T_{\mathrm{GEMM}}/T_{\star}\).
    Columns correspond to representative
    HEALPix resolutions \(r=2\), \(r=5\), and \(r=8\). Darker cells indicate larger
    speedup. The maps show that the largest gains over $\text{GEMM}$ occur away from the
    large-channel region where $\text{GEMM}$ is already competitive.
    }
  \label{fig:exp:speedup}
\end{figure}

For each configuration, we report the oracle speedup over $\text{GEMM}$, as the ratio of runtimes $T_{\text{GEMM}}(c) / T_\star(c)$. Indicatively, the speedup over the $F_{\mathrm{in}} F_{\mathrm{out}}-$plane for HEALPix graph resolutions $r=2,5,8$ is shown in \cref{fig:exp:speedup}. The speedup is $1$ for sufficiently large $F_{\mathrm{in}}, F_{\mathrm{out}}$, which is expected since in that region the oracle is identically the $\text{GEMM}$ implementation. In the rest of the channel parameter space, the $\text{Halo}$ and $\text{Coop-4}$ oracles achieve significant speedup over $\text{GEMM}$, which illustrates that the specialized kernels provide substantial practical benefit in the regimes observed in \cref{sec:results_kernel_regimes}, and not mere boundary effects.

Table~\ref{tab:speedup_over_gemm} reports the speedup of the
measured oracle kernel over $\text{GEMM}$ baseline for each configuration. Across the full
complete grid $\mathcal{C}$, the oracle portfolio $\mathcal{K}$ gives a geometric mean speedup of
$3.86\times$ over $\text{GEMM}$. 
The conditional rows focus on those subsets of $\mathcal{C}$ where the specialized kernels dominate. In the non-$\text{GEMM}$ oracle subset, where either $\text{Halo}$ or $\text{Coop-4}$ is fastest, the geometric mean speedup rises to \(5.4\times\). This is not only a small marginal effect, as
the non-$\text{GEMM}$ subset contains 512 of the 648 measured configurations. $\text{Halo}$ gives
a geometric mean speedup of \(4.78\times\) in its oracle region, while $\text{Coop-4}$
achieves \(5.76\times\) in its own oracle region. 

\begin{table}[h]
\centering

\caption{
Speedup of the oracle portfolio $\mathcal{K}$ over the $\text{GEMM}$ baseline on the complete candidate grid $\mathcal{C}$. The non-$\text{GEMM}$ subset contains configurations where the oracle selects either $\text{Halo}$ or $\text{Coop-4}$. Speedups are aggregated using geometric mean.
}
\label{tab:speedup_over_gemm}

\begin{tabular}{lrrrrr}
\hline
Oracle Subset & \(n\) & GeoMean & Median & P90 & Max \\
\hline
All & 648 & \(3.87\times\) & \(4.04\times\) & \(14.28\times\) & \(19.28\times\) \\
Non-GEMM & 518 & \(5.40\times\) & \(5.96\times\) & \(14.50\times\) & \(19.28\times\) \\
Halo & 174 & \(4.77\times\) & \(5.72\times\) & \(14.66\times\) & \(15.54\times\) \\
Coop-4 & 344 & \(5.76\times\) & \(6.05\times\) & \(14.36\times\) & \(19.28\times\) \\
\hline
\end{tabular}
\end{table}

\subsection{Memory Footprint}
\label{sec:results_mem_footprint}

\begin{figure}[h]
  \centering
  \includegraphics[width=\linewidth]{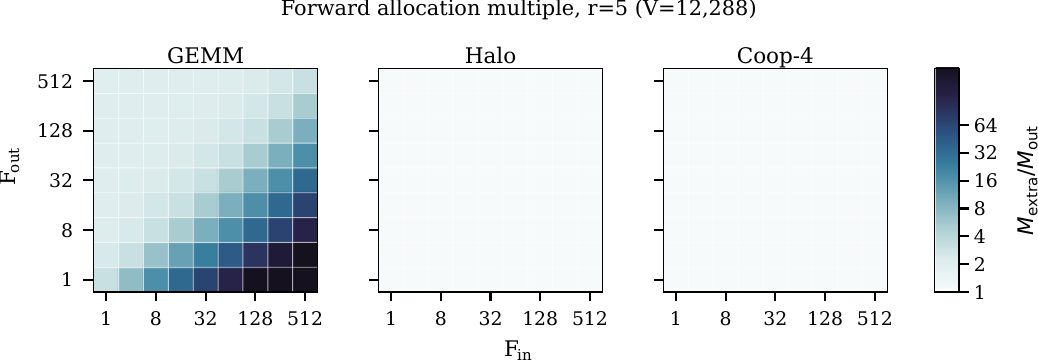}
    \caption{
    Forward allocation multiple for the \text{ GEMM, Halo}, and \text{Coop-4}
    implementations at \(r=5\) (\(V=12{,}288\)). Each cell reports
    \(M_{\mathrm{extra}}(c)/M_{\mathrm{out}}(c)\), where \(M_{\mathrm{out}}\) is the size
    of the output tensor. A value of \(1\times\) means that the forward pass allocates
    approximately one output-sized buffer, while larger values indicate additional
    temporary materialization.
    }
  \label{fig:exp:memory_multiple}
\end{figure}

We also measure the temporary CUDA tensor memory required by each implementation.
For each call of a portfolio implementation $k \in \mathcal{K}$, we record the live PyTorch CUDA allocator memory before
the call and the peak allocator memory during the call, and define by
$M_{\mathrm{extra},k}(c)$ their difference.  We report the \textit{forward allocation multiple}
\(\rho_k(c) = M_{\mathrm{extra},k}(c) / M_{\mathrm{out},k}(c)\) in 
\cref{fig:exp:memory_multiple}. A value of \(1\times\)
indicates that the implementation allocates no additional tensor memory beyond
the output. The fused CUDA kernels remain close to this lower bound across the
channel plane, while the \text{GEMM} baseline requires additional
temporary tensors, due to neighborhood gathering and intermediate materialization.

Now since every implementation must allocate the output tensor, we also calculate the intermediate
temporary memory $M_{\mathrm{tmp},k}(c) = M_{\mathrm{extra},k}(c) - M_{\mathrm{out},k}(c)$. Exact allocation sizes of $M_{\mathrm{out},k}, M_{\mathrm{tmp},k}\; \forall k\in\mathcal{K}$ are detailed in \cref{tab:memory_representative}, where representative configurations are selected from the empirical winner maps, one from each stable regime. The theoretical arithmetic-intensity curve is used as a guide for interpreting the regimes, but the selected points are chosen from the measured kernel winners rather than from the model boundary alone. 
The measured GEMM temporary allocation matches the estimate of \cref{eqn:mem_temp_gemm}
for all representative regimes in \cref{tab:memory_representative}. The fused
Halo and Coop-4 backends do not materialize the gathered, weighted, or
matrix-product intermediates used by the dense backend, and their measured
backend-local temporary allocation is therefore zero beyond the output tensor at this scale, as expected. The effect is most visible in the input-reduction case, where the output is
only \(0.375\) MiB but GEMM allocates \(24.0\) MiB of temporary memory.

\begin{table}[t]
\centering
\caption{Forward memory at $r=5$ ($V=12{,}288$), in MiB. Halo and Coop-4
allocate no temporary memory beyond the output in all cases.
$\widehat{M}_{\mathrm{tmp}}$ is the estimate of \cref{eqn:mem_temp_gemm}.}
\label{tab:memory_representative}
\begin{tabular}{lrrrrr}
\hline
Regime & $F_{\mathrm{in}}$ & $F_{\mathrm{out}}$ & $M_{\mathrm{out}}$ &
$\widehat{M}_{\mathrm{tmp}}$ & $M_{\mathrm{tmp,GEMM}}$ \\
\hline
Low-channel & 1 & 1 & 0.047 & 0.094 & 0.094 \\
Output-exp. & 8 & 256 & 12.000 & 12.375 & 12.375 \\
Input-red. & 256 & 8 & 0.375 & 24.000 & 24.000 \\
Large-channel & 256 & 256 & 12.000 & 24.000 & 24.000 \\
\hline
\end{tabular}
\end{table}

\Cref{tab:memory_reduction_oracle} reports the reduction in total forward
allocation obtained by the runtime oracle. The ratio is computed against the
GEMM implementation, $M_{\mathrm{extra,GEMM}}(c) / M_{\mathrm{extra},\star}(c)$ aggregated over all configurations $c \in \mathcal{C}$.
Across all configurations, the oracle reduces total forward allocation by
\(5.00\times\) geometric mean relative to \text{GEMM}. On the non-GEMM oracle subset, the reduction increases to
\(7.49\times\) . The largest reductions occur
in the \text{Coop-4} region, where the output tensor is small and temporary
materialization in \text{GEMM} dominates the forward allocation.

\begin{table}[h]
\centering
\caption{
Memory reduction of the runtime oracle over GEMM on the complete
candidate grid for \(r=1,\ldots,8\). The non-GEMM subset contains
configurations where the runtime oracle selects either Halo or Coop-4.
}
\label{tab:memory_reduction_oracle}
\begin{tabular}{lrrrr}
\hline
Subset & \(n\) 
 &  GeoMean & Median & P90  \\
\hline
All
& 648 & \(5.00\times\) & \(2.25\times\) & \(65.00\times\)
 \\

Non-GEMM 
& 518 & \(7.49\times\) & \(3.00\times\) & \(106.60\times\)
 \\

Halo 
& 174 & \(2.17\times\) & \(2.05\times\) & \(2.25\times\)
\\

Coop-4 
& 344 & \(14.03\times\) & \(9.00\times\) & \(171.67\times\)
\\

GEMM 
& 130 & \(1.00\times\) & \(1.00\times\) & \(1.00\times\)
\\
\hline
\end{tabular}
\end{table}

\subsection{Memory-Traffic Behavior of the Custom CUDA Kernels}
\label{sec:results_nsight_custom}

We further conduct a diagnostic experiment, to assess the specialized kernels Halo, Coop-4 against the Direct variant introduced in \cref{sec:impls:direct}. Each kernel is exercised in its own target regime, to isolate the effect of the two regime-specific designs, shared-memory reuse and cooperative input-channel reduction, from the benefit of the fusion itself. The large-channel case is handled by GEMM and is not profiled here. We used Nsight Compute \cite{refs:code:nvidia_nsight_compute} to collect runtime, DRAM and L2 traffic measurements following the process of \cite{refs:roofline_hierarchical}. The metrics are reported in \cref{tab:nsight_targeted}.

\begin{table}[h]
\centering
\caption{Nsight Compute measurements at $r=5$ ($V=12{,}288$) on the RTX 3060,
comparing each custom kernel with the Direct kernel in its target regime.}
\label{tab:nsight_targeted}
\setlength{\tabcolsep}{4pt}
\begin{tabular}{llrrr}
\hline
Regime ($F_{\mathrm{in}}\!\to\!F_{\mathrm{out}}$) & Kernel & Time (ms) & DRAM (MB) & L2 (MB) \\
\hline
Output-exp. ($3\!\to\!256$) & Direct & 0.460 & 12.68 & 131.40 \\
                            & Halo   & 0.251 & 13.07 & 17.31 \\
\hline
Input-red. ($256\!\to\!3$)  & Direct & 1.606 & 14.92 & 41.76 \\
                            & Coop-4 & 0.361 & 73.67 & 99.86 \\
\hline
\end{tabular}
\end{table}

In the output-expansion regime, Halo is $1.8 \times$ faster than Direct with similar DRAM traffic but with $7.6 \times$ less L2 traffic. This supports the intended use of shared memory staging, that is, neighborhood input features are reused across nodes and output channels without being fetched from global memory. In the input-reduction regime, Coop-4 is $4.5 \times$ faster then Direct, although it is observed to move more data than the latter ($4.9 \times$ the DRAM and $2.4 \times$ the L2 traffic). So, its benefit comes from the increased $F_{\mathrm{in}}-$parallelism, which is the second limiting factor in this regime other than data movement.

\subsection{Adaptive Speed-oriented Dispatchers}

We trained both the LightGMB and the RSS-speed selector models described in \cref{sec:adaptive_selection}, following a $60\%/10\%/30\%$ train-validation-test split \cite{@refs:dispatch:sparsematmul} on the benchmarked configurations set $\mathcal{C}$. Following prior heuristic selection work \cite{@refs:dispatch:sparsematmul}, we evaluate the trained models using the \emph{mean normalized performance} metric $    \mathrm{NormPerf}(c) = T_{s_\theta (c)}(c) / T_\star(c)$. Since exact winner classification and mean normalized performance can be misleading when several implementations have only marginally different runtimes, we also report regret and within-$\epsilon$ oracle rates. \cref{tab:selector_test_and_calibrated} summarizes the findings.

\begin{table}[h]
\centering
\caption{Selector performance on the $n=195$ held-out configurations.
Regret is $T_{s(c)}(c)/T_\star(c)$ relative to the measured oracle;
normalized performance is its inverse, averaged over configurations.}
\label{tab:selector_test_and_calibrated}
\begin{tabular}{lrr}
\hline
Metric & LightGBM & RSS-speed \\
\hline
Exact agreement & 94.87\% & 92.78\% \\
Within $10\%$ of oracle & 96.92\% & 97.42\% \\
Mean regret & $1.011\times$ & $1.012\times$ \\
Mean normalized perf. & 99.22\% & 99.15\% \\
P99 regret & $1.363\times$ & $1.284\times$ \\
Maximum regret & $1.559\times$ & $1.931\times$ \\
\hline
\end{tabular}
\end{table}

On the held-out configurations, RSS-speed selects a backend within $10\%$ of
the oracle in $97.4\%$ of cases, comparable to LightGBM ($96.9\%$), and its
mean regret ($1.012\times$) and P99 regret ($1.284\times$) are on par with or
lower than those of LightGBM ($1.011\times$, $1.363\times$). LightGBM agrees
exactly with the oracle more often ($94.9\%$ against $92.8\%$) and has a lower
maximum regret ($1.56\times$ against $1.93\times$), consistent with the
higher flexibility of a tree ensemble over a few analytic boundaries. Given
the size of the test set, the two selectors are comparable overall, while
RSS-speed requires only nine fitted parameters.

\section{Memory-Aware Dispatching: End-to-End Application}

To illustrate the effects of our memory-aware selection logic, we study an end-to-end inference application of omnidirectional image denoising. We adopt the architecture of SphereDRUNet \cite{refs:oslo_spheredrunet}, instantiated at input resolution $r=9$ ($V=3,145,728$ nodes), batch size of 1 and FP32. The stem maps the three input channels to 64 channels at this full resolution, the encoder progressively reduces the spatial resolution while increasing the channel count, and the decoder mirrors this structure by incorporating skip connections. Each layer is implemented with OSLO and is dispatched independently according to RSS-memory. We benchmark using synthetically generated inputs and weights. To make the experiment reproducible across devices, we consider a \textit{per-layer} cap of allowed allocated temporary memory $M_{\textrm{cap}}$ , whereas a more realistic scenario can be extended to consider the currently available memory of the device, and is left as future work. 
We sweep the GEMM temporary-memory budget over $M_{\textrm{cap}}\in\{0,512,768,1024,1152,1536,2304\}\ \mathrm{MiB}.$ Our reasoning is motivated by the fact that the cap value \(1536\) MiB is a meaningful threshold in this architecture. Indeed, at
\(r=9\), a full-resolution \(64\to64\) OSLO layer has $\widehat{M}_{\mathrm{tmp,GEMM}}
=
4V\max(2\cdot64,64+64)
=
1536\ \mathrm{MiB}.$ Therefore, budgets below \(1536\) MiB forbid GEMM for these memory-critical
full-resolution layers, while a budget of \(1536\) MiB admits them.  
The \(2304\) MiB point provides a
looser-budget comparison close to RSS-speed.

\begin{table}[h]
\centering
\caption{SphereDRUNet feature scales at $r=9$ (batch size 1, FP32).
$\widehat{M}_{\mathrm{tmp,GEMM}}$ is the estimate of \cref{eqn:mem_temp_gemm}
for a layer with equal input and output channels.}
\label{tab:dru_feature_scales}

\begin{tabular}{rrrr}
\hline
$r$ & Channels & Features (MiB) & $\widehat{M}_{\mathrm{tmp,GEMM}}$ (MiB) \\
\hline
9 & 64  & 768 & 1536 \\
8 & 128 & 384 & 768 \\
7 & 256 & 192 & 384 \\
6 & 512 & 96  & 192 \\
\hline
\end{tabular}
\end{table}

\begin{figure}[h]
  \centering
  \includegraphics[width=\linewidth]{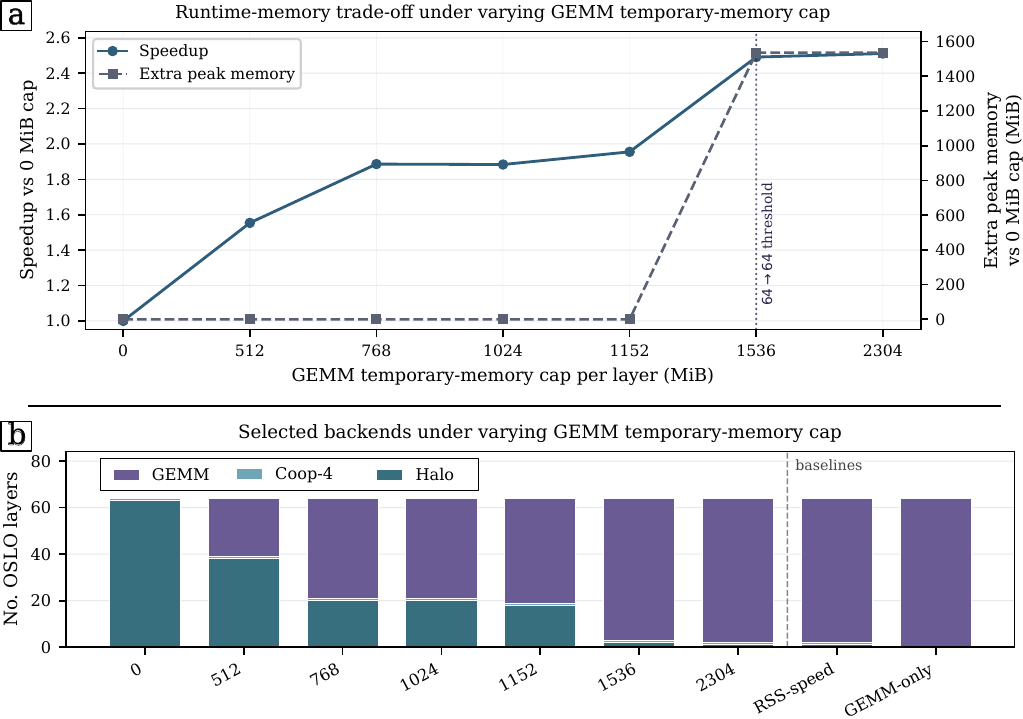}
    \caption{
    End-to-end memory-aware dispatch on SphereDRUNet at \(r=9\). (a) Speedup over the zero-budget configuration and extra peak memory against the GEMM temporary-memory cap. (b) Number of layers assigned to each backend. The RSS-speed and GEMM-only operate as unconstrined baselines, not cap values.
    }
  \label{fig:exp:end_to_end_results}
\end{figure}

The cap sweep in \cref{fig:exp:end_to_end_results} shows how the memory-aware selector behaves as the allowed GEMM temporary-memory budget increases. When GEMM is disabled, almost all layers use the fused implementations. This \emph{zero-budget} configuration gives the lowest measured peak memory, but also the highest execution time, and is used as the baseline for the speedups reported next.
As the budget increases, GEMM is selected in progressively more layers. Already at a cap of $512$~MiB, the speedup reaches $1.55\times$, while at $768$~MiB it increases to $1.89\times$. With a cap of $1152$~MiB, the speedup reaches $1.95\times$, corresponding to a $49\%$ reduction in runtime, compared with the $60\%$ reduction obtained with unrestricted selection. At this point, only $19$ of the $64$ layers still use the fused implementations, while the measured network-level peak memory remains unchanged. This indicates that the temporary allocations of these GEMM layers do not exceed the memory peak already reached at other points during the network execution.
In constrast, at a cap of $1536$~MiB, GEMM becomes admissible for the full-resolution $64\to64$ layers at $r=9$. As a result, $16$ additional layers switch to GEMM, increasing the speedup to $2.51\times$, but also increasing the measured peak memory by about $1.5$~GiB compared with the zero-budget configuration. Increasing the cap further to $2304$~MiB does not change the execution time or peak memory, since no further backend selections change.

Thus, the results show that a large part of the execution-time improvement can be obtained without increasing the memory peak. The remaining improvement is associated with a relatively small number of full-resolution layers, which do raise it. This agrees with the temporary-memory model, while also showing that the actual network-level peak depends on which allocations are present at the same time during execution.

\section{Discussion and Limitations}
\label{sec:discussion}

\paragraph*{Algorithm co-design} As shown in \cref{sec:results}, no single implementation is optimal across all graph resolutions and input and output channel counts. Moreover, profiling showed that each backend implementation is optimal in the computational regime it targets, by addressing different bottlenecks and optimization opportunities. The analytical arithmetic intensity model can inform the backend dispatch logic, after following empirical calibration on the target device. The decision the RSS-speed selector depends only on the input dynamics, so a fixed convolutional layer implemented with OSLO and dispatched using RSS-speed, is associated with a specific backend during instantiation without any forward selection logic overhead. While more sophisticated selector models exist, the closed form of RSS-speed allows incorporating additional memory feasibility conditions on-the-fly, leading to the memory-aware selector RSS-memory, without retraining.

\paragraph*{Applications beyond DL} Although we used SphereDRUNet for the end-to-end application evaluation, the OSLO operator is not limited to neural networks. Local averaging or other neighborhood-based filtering operations on spherical signals are some other applications. HEALPix itself is widely used in astronomy and cosmic microwave background analysis applications \cite{resfs:healpix_paper,refs:applications:cmp_maps}. In these settings, the spherical maps may contain large number of vertices and only a few channels, effectively placing the computation in the regimes where our custom fused kernels provide an advantage over GEMM. Benchmarks in these regimes have already been demonstrated in \cref{sec:results}, but complete scientific applications are left for future work.

\paragraph*{From operator-level to network-level execution} The speedups obtained for individual input dynamics configurations do not necessarily translate to equally large improvements, when evaluating a complete network. That is consistent with Amdahl's law, and depends on what share of runtime and computation each regime gets from the convolution layers of the architecture at hand. In architectures where most layers fall into the large-channel regime, GEMM will be favored, so RSS-speed may provide only marginally better runtime.

\paragraph*{Speed-memory trade-off} Using the memory-aware RSS-memory selector, we demonstrated that for a fixed temporary memory cap, it is possible for the runtime to be improved without increasing the total memory peak of the application. Indeed, an individual
layer does not always contribute to the maximum memory consumed, rather the peak also depends on the intermediate activations needing to be stored in memory as well during the execution of a network. Therefore, even though the per-layer memory budget does not directly translate to the application memory budget scenario, RSS-memory allows selecting different combinations of backends for a single fixed architecture, depending on the requirements.

\paragraph*{Limitations and future directions} The analytical arithmetic intensity model is derived based on idealized data movement conditions. In practice, RSS-speed must be calibrated on each target GPU to fit the actual boundaries, consistent with the well known practice of autotuning \cite{ref:impl:cutlass}. Nevertheless, calibrating a single, unified selector on benchmarked measurements from many devices is a promising direction \cite{refs:dispatch:gemm}. In addition, the temporary-memory budget derivation concerns the per-GEMM layer temporary allocations, not the end-to-end application memory requirements. It is reiterated that the memory peak of an application also depends on intermediate activations and outputs, so the results presented in this work do not guarantee that an entire DL network fits in the device. Other GPU platforms, larger batch sizes, backward
execution, and applications outside deep learning are left for future work.

\section{Conclusion}
\label{sec:conclusion}

In this work, we showed that the GPU performance of OSLO spherical
convolution depends on the resolution and the input and output
channel dimensions. We derived an analytical arithmetic-intensity
model and, together with operator-level measurements, identified
the regimes where each of the implemented backends Halo, Coop-4, and GEMM is preferable. Across 648 configurations, the oracle portfolio achieves a geometric mean
speedup of $3.85\times$ over GEMM. The RSS-speed selector chooses
the fastest backend in $92.78\%$ of the held-out configurations,
with a mean regret of only $1.012\times$.

At an end-to-end deep learning application level, the improvement from RSS-speed is smaller,
since most layers at the selected configurations already favor GEMM. However,
RSS-memory allows us to trade execution time for lower memory
requirements. With a temporary-memory budget of $1152$ MiB,
the selector achieves approximately 1.96$\times$ speedup over
the zero-budget configuration without increasing the measured
network memory peak. Increasing the budget further allows
approximately 2.51$\times$ speedup, at the cost of about
1.54 GiB of additional peak allocation.

Overall, these results show that using multiple GPU backends
provides both acceleration in the appropriate channel regimes
and a way to control temporary-memory requirements. The results
are based on single-sample forward execution on the RTX 3060,
and their extension to other GPU platforms remains to be evaluated.

\bibliographystyle{IEEEtran}
\bibliography{references}


\end{document}